\documentclass[journal]{IEEEtran}
\usepackage[english]{babel} 	
\usepackage{amssymb}
\usepackage{amsmath}
\usepackage{txfonts}
\usepackage{mathdots}
\usepackage[classicReIm]{kpfonts}
\usepackage{graphicx}
\graphicspath{{figures/}}
\usepackage[table]{xcolor}
\usepackage{setspace}
\usepackage{times}
\usepackage{fancyhdr} 
\usepackage{scrextend}
\usepackage{xurl}
\usepackage[breaklinks=true]{hyperref}
\usepackage{enumitem}
\usepackage{indentfirst}

\usepackage{siunitx}
\DeclareSIUnit{\none}{-} 
\DeclareSIUnit{\bar}{bar} 
\definecolor{RWTH_Blue_1}{rgb}{0.00000,0.32941,0.62353}
\definecolor{RWTH_Gray_2}{rgb}{0.39216,0.39608,0.40392}
\definecolor{RWTH_Red_1}{rgb}{0.80000,0.02745,0.11765}
\usepackage{booktabs}
\usepackage{multirow}
\usepackage{array}
\usepackage[acronym,nonumberlist,nogroupskip,nopostdot]{glossaries}\glsdisablehyper
\usepackage{pgfplots} 
\pgfplotsset{compat=newest}
\usepackage{tikz}
\usetikzlibrary{positioning}
\usetikzlibrary{arrows,shapes,backgrounds,positioning,plotmarks}
\usetikzlibrary{calc}
\usepackage{svg}
\usepackage{optidef}
\usepackage{bm}
\usepackage{scalefnt}
\usepackage[labelformat=simple]{subcaption}

\usepackage{upgreek}
\usepackage{float}
\usepackage{makecell}
\usepackage{pifont}
\usepackage{soul}
\usepackage[percent]{overpic}
\usepackage{circuitikz}

\newcommand{\V}[1]{\boldsymbol{#1}} 
\newcommand{\M}[1]{\mathbf{#1}} 
\newcommand\norm[1]{\left\lVert#1\right\rVert}
\ifCLASSINFOpdf
\else
\fi
\begin{document}
\bstctlcite{BSTcontrol}

\newacronym{1d}{1D}{one-dimensional}
\newacronym{2dof}{2DoF}{two-degree-of-freedom}
\newacronym{ac}{AC}{air conditioning}
\newacronym{acac}{ACAC}{Aachen accelerated stress test}
\newacronym{acl}{ACL}{anode catalyst layer}
\newacronym[plural=BEVs, longplural=battery electric vehicles]{bev}{BEV}{battery electric vehicle}
\newacronym{bop}{BoP}{balance of plant}
\newacronym[plural=CLs, longplural=catalyst layers]{cl}{CL}{catalyst layer}
\newacronym{ccl}{CCL}{cathode catalyst layer}
\newacronym{co2}{CO\textsubscript{2}}{carbon dioxide}
\newacronym{cvmu}{CVMU}{cell voltage monitoring unit}
\newacronym{ecu}{ECU}{electronic control unit}
\newacronym{ekf}{EKF}{extended Kalman filter}
\newacronym[plural=EMSs, longplural=energy management strategies]{ems}{EMS}{energy management strategy}
\newacronym{eod}{EOD}{electro-osmotic drag}
\newacronym[plural=FCs, longplural=fuel cells]{fc}{FC}{fuel cell}
\newacronym[plural=FCEVs, longplural=fuel cell electric vehicles]{fcev}{FCEV}{fuel cell electric vehicle}
\newacronym[plural=GDLs, longplural=gas diffusion layers]{gdl}{GDL}{gas diffusion layer}
\newacronym{h2}{H\textsubscript{2}}{hydrogen}
\newacronym{h2o}{H\textsubscript{2}O}{water}
\newacronym{hil}{HiL}{Hardware-in-the-Loop}
\newacronym{hor}{HOR}{hydrogen oxidation reaction}
\newacronym{hrb}{HRB}{hydrogen recirculation blower}
\newacronym{hv}{HV}{high-voltage}
\newacronym{icac}{iCAC}{indirect charge air cooler}
\newacronym{igpc}{IGPC}{implicit generalized predictive control}
\newacronym{kkt}{KKT}{Karush-Kuhn-Tucker}
\newacronym{lh}{LH}{long haul}
\newacronym{lmpc}{LMPC}{linear MPC}
\newacronym{ltv}{LTVMPC}{linear time-varying MPC}
\newacronym[plural=MEAs, longplural=membrane electrode assemblies]{mea}{MEA}{membrane electrode assembly}
\newacronym{mae}{MAE}{mean absolute error}
\newacronym{miptems}{MIPTEMS}{Mutually-Informed Predictive Thermal-Energy Management Strategy}
\newacronym{mse}{MSE}{mean squared error}
\newacronym{mpc}{MPC}{model predictive control}
\newacronym[plural=MPLs, longplural=microporous layers]{mpl}{MPL}{microporous layer}
\newacronym[plural=NEVs, longplural=new energy vehicles]{nev}{NEV}{new energy vehicle}
\newacronym{n2}{N\textsubscript{2}}{nitrogen}
\newacronym[plural=NLPs, longplural=nonlinear programs]{nlp}{NLP}{nonlinear program}
\newacronym{nmpc}{NMPC}{nonlinear MPC}
\newacronym{o2}{O\textsubscript{2}}{oxygen}
\newacronym{ocp}{OCP}{optimal control problem}
\newacronym{ocv}{OCV}{open-circuit voltage}
\newacronym[plural=ODEs, longplural=ordinary differential equations]{ode}{ODE}{ordinary differential equation}
\newacronym{orr}{ORR}{oxygen reduction reaction}
\newacronym{pem}{PEM}{proton-exchange membrane}
\newacronym[plural=PEMFCs, longplural=proton-exchange membrane fuel cells]{pemfc}{PEMFC}{proton-exchange membrane fuel cell}
\newacronym[plural=PHEVs, longplural=plug-in hybrid electric vehicles]{phev}{PHEV}{plug-in hybrid electric vehicle}
\newacronym{qp}{QP}{quadratic program}
\newacronym{rcp}{RCP}{rapid control prototyping}
\newacronym{rmse}{RMSE}{root mean squared error}
\newacronym{rti}{RTI}{real-time iteration}
\newacronym{siso}{SISO}{single-input single-output}
\newacronym{soc}{SoC}{state of charge}
\newacronym{sqp}{SQP}{sequential quadratic programming}
\newacronym{tme}{TME}{Chair of Thermodynamics of Mobile Energy Conversion Systems}
\newacronym[plural=TMSs, longplural=thermal management strategies]{tms}{TMS}{thermal management strategy}
\newacronym{tscs}{TSCS}{test stand control system}
\newacronym{vecto}{VECTO}{Vehicle Energy Consumption Calculation Tool}

%

\renewcommand{\thesection}{\arabic{section}}
\renewcommand{\thesubsection}{\thesection.\arabic{subsection}}
\renewcommand{\thesubsubsection}{\thesubsection.\arabic{subsubsection}}
\setcounter{secnumdepth}{3}
\renewcommand{\thesubsectiondis}{\thesubsection}
\renewcommand{\thesubsubsectiondis}{\thesubsubsection}
\renewcommand{\thetable}{\arabic{table}}
\renewcommand{\figurename}{Figure}\renewcommand{\tablename}{Table}

\title{Energy and Thermal Management for Fuel Cell Electric Trucks -- Part I: Modeling and Predictive Coupling}
\author{Nikolai~Weber, Felix~Kleinheinz, Markus~Auer, Maximilian~Basler, and~Heike~Vallery%
\thanks{\textbf{\textit{Author's version.}} This is the author's version of Part~I of a two-part article published in \textit{atp magazin}, vol. 68, no. 10/2026, pp. 68--75, DOI: \href{https://doi.org/10.17560/atp.v68i10.2866}{10.17560/atp.v68i10.2866} (Part~I) and vol. 68, no. 11--12/2026, pp. 87-94, DOI:  \href{https://doi.org/10.17560/atp.v68i11-12.2867}{10.17560/atp.v68i11-12.2867} (Part~II). The published article may differ from this version.
Please cite the published article: N. Weber, F. Kleinheinz, M. Auer, M. Basler, and H. Vallery, ``Energy and Thermal Management for Fuel Cell Electric Trucks -- Part I: Modeling and Predictive Coupling'', \textit{atp magazin}, vol. 68, no. 10/2026, pp. 68--75, 2026. DOI: \href{https://doi.org/10.17560/atp.v68i10.2866}{10.17560/atp.v68i10.2866}.}%
\thanks{N.~Weber, M.~Basler, and H.~Vallery are with the Institute of Automatic Control, RWTH Aachen University, Aachen, Germany.}%
\thanks{F.~Kleinheinz and M.~Auer are with MAHLE International GmbH, Stuttgart, Germany.}}
\markboth{Author's version of an article published in atp magazin, no. 10/2026. Please cite the published article.}{Weber et al.: Energy and Thermal Management for Fuel Cell Electric Trucks -- Part I: Modeling and Predictive Coupling}
\maketitle

\begin{abstract}
In fuel cell electric trucks, energy and thermal management are strongly coupled through fuel cell power, their waste heat, and thermal auxiliary loads. Part~I of this two-part contribution introduces the Mutually-Informed Predictive Thermal-Energy Management Strategy (MIPTEMS). The approach retains separate predictive strategies for energy and thermal management and coordinates them via the bidirectional exchange of predicted trajectories. Control-oriented models capture the relevant system dynamics, while dedicated optimization problems formulate both strategies and their mutual coupling.
\end{abstract}

\Gls{fc} electric heavy-duty trucks are a promising option for decarbonizing \gls{lh} freight transport since they combine local zero-emission operation with short refueling times and long driving ranges. Although powertrain sizing defines the nominal power capacity of the truck, efficient and robust operation also depends on the allocation of power flows, the rejection of waste heat, and the ability to keep the system components within their admissible temperature ranges~\cite{najmi_thermal_2025}. Conventionally, an \gls{ems} determines the power split between the \glspl{fc} and the battery~\cite{kandidayeniHealthawareEnergyManagement2022}, while a \gls{tms} regulates stack and coolant temperatures through thermal actuators such as pumps and fans~\cite{varlesePredictiveFuelCell2025}.

However, \gls{ems} and \gls{tms} are strongly coupled through the interaction of electrical power flows and heat generation. The \gls{fc} power requested by the \gls{ems} determines the waste heat that must be rejected by the thermal system, while the cooling actuators, controlled by the \gls{tms}, represent electrical loads that affect the \gls{hv} bus power balance and hydrogen consumption~\cite{najmi_thermal_2025}. 
Sustained high traction power increases thermal loads, while low vehicle speeds, steep road gradients, and high ambient temperatures limit the available heat rejection. As a result, thermal limitations affect not only the electrical consumption of the cooling actuators, such as fans and pumps, but can also constrain the admissible \gls{fc} power~\cite{bosserVerifiedPEMFCHeavyduty2025}.

This contribution introduces the \gls{miptems} for \gls{fc} electric trucks. It addresses the coupled energy and thermal management problem using a bidirectionally coupled \gls{mpc} strategy. Rather than treating energy and thermal management as separate supervisory tasks, the proposed approach retains dedicated predictive \gls{ems} and \gls{tms} and coordinates them through the bidirectional exchange of future \gls{fc} power and thermal auxiliary-load trajectories. This enables the explicit consideration of physical system constraints, route-preview information, and the mutual interaction between electrical power flows and thermal loads. The \gls{ems} therefore takes the energetic impact of future cooling demand into account, while the \gls{tms} considers the thermal load of future power-split decisions. This allows thermally critical operating conditions to be anticipated early, reducing hydrogen consumption and improving robustness under demanding \gls{lh} conditions.
The following section first presents the considered vehicle architecture, the roles and challenges of the \gls{ems} and \gls{tms}, and relevant trends in current research. Based on the resulting control problem and identified research gap, Section~\ref{sec:2_IEaTM} derives the control-oriented models and formulates the proposed \gls{miptems}, including the predictive \gls{ems} and \gls{tms} optimization problems and their bidirectional coupling. Finally, Section~\ref{sec:3_Conclusion} summarizes the main findings of Part~I and provides an outlook on the simulation-based evaluation presented in Part~II.
\section{Fuel Cell Electric Trucks}\label{sec:1_EaTM}

\subsection{Setup and Components}\label{subsec:Setup}

\Gls{fc} electric trucks employ an electric powertrain consisting of an electric motor, a battery, and one or multiple \gls{fc} systems, which convert hydrogen into electrical power. In addition, the vehicle comprises further electrical consumers such as the thermal system, air conditioning, and other onboard auxiliaries. Within this architecture, the \gls{fc} system and the battery jointly supply propulsion and auxiliary power, while the battery also absorbs recuperated braking energy and buffers dynamic load variations. Among the various \gls{fc} technologies, the \gls{pem} \gls{fc} is the predominant choice for heavy-duty automotive applications nowadays because of its high power density and comparatively low operating temperature range of \SIrange{55}{80}{\celsius}. The \gls{fc} system includes an \gls{fc} stack and its \gls{bop}, in particular an electric air compressor and a \gls{hrb}. 

Dual-stack architectures currently dominate the market for available \gls{fc} truck platforms. Examples include the \textit{NextGenH2 Truck} by \textit{Mercedes-Benz} with $2\times$\SI{150}{\kilo\watt} \gls{fc} systems~\cite{DaimlerTruckPresents2026} and the \textit{Hyundai XCIENT} with $2\times$\SI{110}{\kilo\watt} stacks~\cite{hyundaimotorcompanyXCIENTFuelCell2025}. In high-power applications, appropriately designed \gls{ems} can leverage multi-stack systems to enhance efficiency, durability, and reliability~\cite{qiuProgressChallengesMultistack2023}. By contrast, \textit{cellcentric} recently introduced its next-generation \gls{fc} system as a single-packaging solution delivering up to \SI{350}{\kilo\watt}~\cite{cellcentricgmbh&cokgEuropapremiereAufIAA2024}.

\begin{figure*}[!ht] 
    \centering
    \begin{subfigure}[b]{1\linewidth}
        {%
        \fontsize{10}{6}\selectfont
        \def\svgwidth{1\linewidth}
        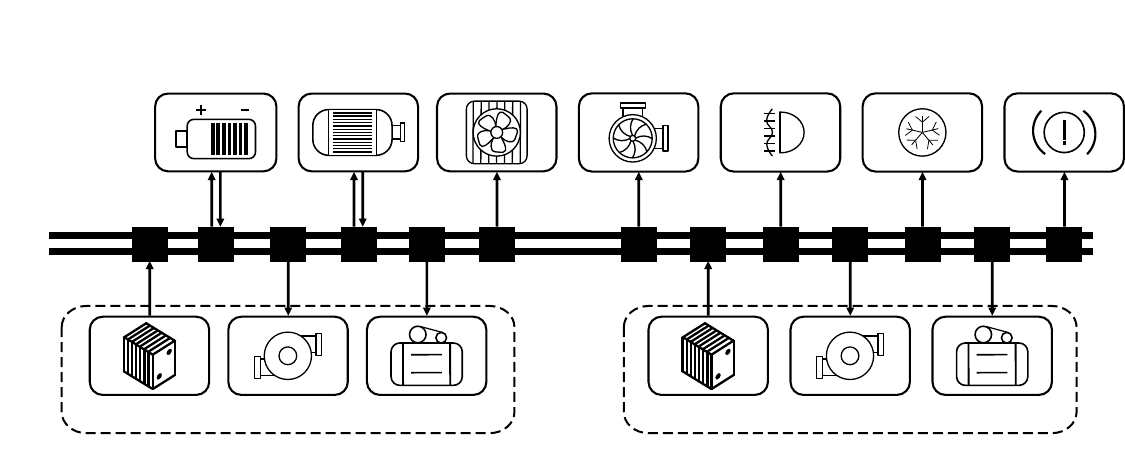%
        }%
        \caption{}
        \label{fig:hvsys}
    \end{subfigure}
    \begin{subfigure}[b]{1\linewidth}
        \centering
        {%
        \fontsize{10}{11}\selectfont
        \def\svgwidth{1\textwidth}
        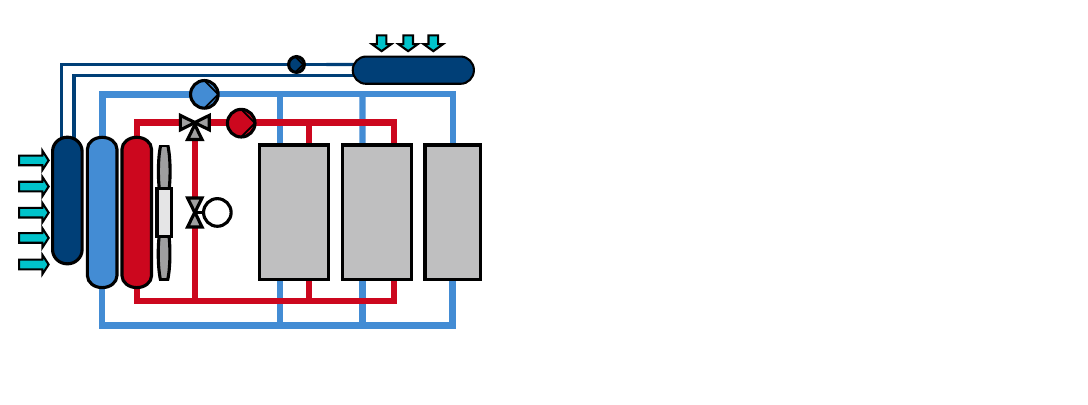%
        }%
        \caption{}
        \label{fig:tms}
    \end{subfigure}
    \caption{Architecture of the considered \gls{fc} electric truck: \subref{fig:hvsys}~electrical powertrain and components, \subref{fig:tms}~thermal system with focus on the \gls{fc} modules~\cite{mahleaftermarketgmbhThermalManagementElectric}.}
    \label{fig:atp_1}
\end{figure*}

This article investigates a representative heavy-duty \gls{fc} electric truck architecture (Fig.~\ref{fig:hvsys}) with a maximum gross vehicle weight of \SI{40}{\tonne}. 
The truck features two \gls{fc} systems, each equipped with a \SI{140}{\kilo\watt} stack connected to the \gls{hv} bus via a DC/DC converter. The powertrain also comprises a \SI{120}{\kilo\watt\hour} Li-ion battery and an electric traction motor with a continuous mechanical power of \SI{360}{\kilo\watt}.
The thermal system includes a radiator fan with a nominal electrical power of \SI{40}{\kilo\watt} and a coolant pump for the \gls{fc} systems with a nominal electrical power of \SI{2,5}{\kilo\watt}. These components remove waste heat from the \gls{fc} systems and ensure thermally safe operation under real-world driving conditions. 

The thermal system (Fig.~\ref{fig:tms}) features multiple cooling circuits at different temperature levels: (1)~a circuit for the \gls{ac}, (2)~a low-temperature circuit for the battery, motor, and power electronics, and (3)~a high-temperature circuit for the \gls{fc} systems. The circuits reject heat to the ambient air through dedicated radiators or a condenser, while pumps regulate the coolant flow, and a fan determines the air-side heat transfer~\cite{mahleaftermarketgmbhThermalManagementElectric}. In this contribution, we focus on cooling the \glspl{fc}, as it strongly affects overall system behavior and auxiliary power. We account for all loads of the low-temperature circuit in the vehicle auxiliaries. 

The high-temperature circuit includes a radiator bypass with a 3/2-way valve that remains open at low coolant temperatures and closes above a specific temperature, routing coolant flow through the radiator.
It is connected to each \gls{fc} module, in particular to the stack, to the \gls{icac} in the cathode air path, and to the hydrogen heater in the anode hydrogen path. Besides the \gls{icac} and the compressor, the cathode path of the \gls{fc} system includes an air filter and a humidifier upstream of the stack inlet, as well as a valve downstream of the stack outlet. For completeness, Fig.~\ref{fig:tms} also sketches the hydrogen path on the anode side and the electrical connection to the \gls{hv} bus. 

\begin{figure*}[!ht] 
    \centering
    \begin{subfigure}[b]{0.7\linewidth}
        {%
        \fontsize{10}{11}\selectfont
        \def\svgwidth{1\textwidth}
\begingroup%
  \makeatletter%
  \providecommand\color[2][]{%
    \errmessage{(Inkscape) Color is used for the text in Inkscape, but the package 'color.sty' is not loaded}%
    \renewcommand\color[2][]{}%
  }%
  \providecommand\transparent[1]{%
    \errmessage{(Inkscape) Transparency is used (non-zero) for the text in Inkscape, but the package 'transparent.sty' is not loaded}%
    \renewcommand\transparent[1]{}%
  }%
  \providecommand\rotatebox[2]{#2}%
  \newcommand*\fsize{\dimexpr\f@size pt\relax}%
  \newcommand*\lineheight[1]{\fontsize{\fsize}{#1\fsize}\selectfont}%
  \ifx\svgwidth\undefined%
    \setlength{\unitlength}{413.95865853bp}%
    \ifx\svgscale\undefined%
      \relax%
    \else%
      \setlength{\unitlength}{\unitlength * \real{\svgscale}}%
    \fi%
  \else%
    \setlength{\unitlength}{\svgwidth}%
  \fi%
  \global\let\svgwidth\undefined%
  \global\let\svgscale\undefined%
  \makeatother%
  \begin{picture}(1,0.09316731)%
    \lineheight{1}%
    \setlength\tabcolsep{0pt}%
    \put(0.17563505,0.06392956){\color[rgb]{0,0,0}\makebox(0,0)[lt]{\lineheight{1.25}\smash{\begin{tabular}[t]{l}Thermal system\end{tabular}}}}%
    \put(0,0){\includegraphics[width=\unitlength,page=1]{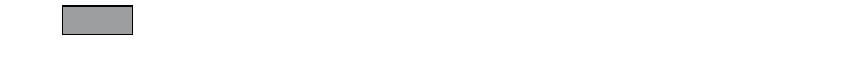}}%
    \put(0.54885827,0.06138778){\color[rgb]{0,0,0}\makebox(0,0)[lt]{\lineheight{1.25}\smash{\begin{tabular}[t]{l}FC BoP\end{tabular}}}}%
    \put(0,0){\includegraphics[width=\unitlength,page=2]{Abb_2Leg.pdf}}%
    \put(0.89128979,0.06138187){\color[rgb]{0,0,0}\makebox(0,0)[lt]{\lineheight{1.25}\smash{\begin{tabular}[t]{l}Others\end{tabular}}}}%
    \put(0,0){\includegraphics[width=\unitlength,page=3]{Abb_2Leg.pdf}}%
    \put(0.17623663,0.01503869){\color[rgb]{0,0,0}\makebox(0,0)[lt]{\lineheight{1.25}\smash{\begin{tabular}[t]{l}AC\end{tabular}}}}%
    \put(0,0){\includegraphics[width=\unitlength,page=4]{Abb_2Leg.pdf}}%
    \put(0.54907052,0.01395692){\color[rgb]{0,0,0}\makebox(0,0)[lt]{\lineheight{1.25}\smash{\begin{tabular}[t]{l}Battery losses\end{tabular}}}}%
    \put(0,0){\includegraphics[width=\unitlength,page=5]{Abb_2Leg.pdf}}%
  \end{picture}%
\endgroup%
        }%
    \end{subfigure}
    \par\medskip 
    \begin{subfigure}[b]{0.3\linewidth}
        {%
        \fontsize{10}{11}\selectfont
        \def\svgwidth{1\textwidth}
\begingroup%
  \makeatletter%
  \providecommand\color[2][]{%
    \errmessage{(Inkscape) Color is used for the text in Inkscape, but the package 'color.sty' is not loaded}%
    \renewcommand\color[2][]{}%
  }%
  \providecommand\transparent[1]{%
    \errmessage{(Inkscape) Transparency is used (non-zero) for the text in Inkscape, but the package 'transparent.sty' is not loaded}%
    \renewcommand\transparent[1]{}%
  }%
  \providecommand\rotatebox[2]{#2}%
  \newcommand*\fsize{\dimexpr\f@size pt\relax}%
  \newcommand*\lineheight[1]{\fontsize{\fsize}{#1\fsize}\selectfont}%
  \ifx\svgwidth\undefined%
    \setlength{\unitlength}{184.25199013bp}%
    \ifx\svgscale\undefined%
      \relax%
    \else%
      \setlength{\unitlength}{\unitlength * \real{\svgscale}}%
    \fi%
  \else%
    \setlength{\unitlength}{\svgwidth}%
  \fi%
  \global\let\svgwidth\undefined%
  \global\let\svgscale\undefined%
  \makeatother%
  \begin{picture}(1,0.76923068)%
    \lineheight{1}%
    \setlength\tabcolsep{0pt}%
    \put(0,0){\includegraphics[width=\unitlength,page=1]{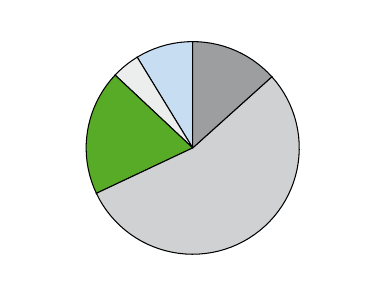}}%
    \put(0.41609599,0.69548945){\color[rgb]{0,0,0}\makebox(0,0)[t]{\lineheight{1.25}\smash{\begin{tabular}[t]{c}$\SI{8.7}{\percent}$\end{tabular}}}}%
    \put(0.3052817,0.63285508){\color[rgb]{0,0,0}\makebox(0,0)[rt]{\lineheight{1.25}\smash{\begin{tabular}[t]{r}$\SI{4.3}{\percent}$\end{tabular}}}}%
    \put(0.63195714,0.66567987){\color[rgb]{0,0,0}\makebox(0,0)[lt]{\lineheight{1.25}\smash{\begin{tabular}[t]{l}$\SI{13.3}{\percent}$\end{tabular}}}}%
    \put(0.17984709,0.36665416){\color[rgb]{0,0,0}\makebox(0,0)[rt]{\lineheight{1.25}\smash{\begin{tabular}[t]{r}$\SI{19.0}{\percent}$\end{tabular}}}}%
    \put(0.73692618,0.14167819){\color[rgb]{0,0,0}\makebox(0,0)[lt]{\lineheight{1.25}\smash{\begin{tabular}[t]{l}$\SI{54.6}{\percent}$\end{tabular}}}}%
  \end{picture}%
\endgroup%
        }%
        \caption{\SI{20}{\celsius}}
        \label{fig:atp_2a}
    \end{subfigure}
    \begin{subfigure}[b]{0.3\linewidth}
        \centering
        {%
        \fontsize{10}{11}\selectfont
        \def\svgwidth{1\textwidth}
\begingroup%
  \makeatletter%
  \providecommand\color[2][]{%
    \errmessage{(Inkscape) Color is used for the text in Inkscape, but the package 'color.sty' is not loaded}%
    \renewcommand\color[2][]{}%
  }%
  \providecommand\transparent[1]{%
    \errmessage{(Inkscape) Transparency is used (non-zero) for the text in Inkscape, but the package 'transparent.sty' is not loaded}%
    \renewcommand\transparent[1]{}%
  }%
  \providecommand\rotatebox[2]{#2}%
  \newcommand*\fsize{\dimexpr\f@size pt\relax}%
  \newcommand*\lineheight[1]{\fontsize{\fsize}{#1\fsize}\selectfont}%
  \ifx\svgwidth\undefined%
    \setlength{\unitlength}{170.07872934bp}%
    \ifx\svgscale\undefined%
      \relax%
    \else%
      \setlength{\unitlength}{\unitlength * \real{\svgscale}}%
    \fi%
  \else%
    \setlength{\unitlength}{\svgwidth}%
  \fi%
  \global\let\svgwidth\undefined%
  \global\let\svgscale\undefined%
  \makeatother%
  \begin{picture}(1,0.83333339)%
    \lineheight{1}%
    \setlength\tabcolsep{0pt}%
    \put(0,0){\includegraphics[width=\unitlength,page=1]{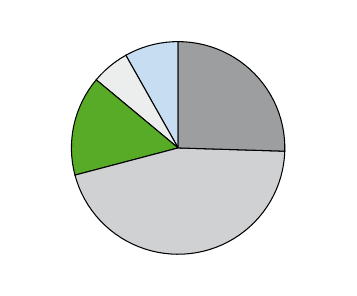}}%
    \put(0.41753712,0.75404987){\color[rgb]{0,0,0}\makebox(0,0)[t]{\lineheight{1.25}\smash{\begin{tabular}[t]{c}$\SI{8.2}{\percent}$\end{tabular}}}}%
    \put(0.29411074,0.678718){\color[rgb]{0,0,0}\makebox(0,0)[rt]{\lineheight{1.25}\smash{\begin{tabular}[t]{r}$\SI{5.8}{\percent}$\end{tabular}}}}%
    \put(0.16339824,0.48139827){\color[rgb]{0,0,0}\makebox(0,0)[rt]{\lineheight{1.25}\smash{\begin{tabular}[t]{r}$\SI{15.2}{\percent}$\end{tabular}}}}%
    \put(0.59789334,0.04648976){\color[rgb]{0,0,0}\makebox(0,0)[t]{\lineheight{1.25}\smash{\begin{tabular}[t]{c}$\SI{45.4}{\percent}$\end{tabular}}}}%
    \put(0.75758894,0.63098601){\color[rgb]{0,0,0}\makebox(0,0)[lt]{\lineheight{1.25}\smash{\begin{tabular}[t]{l}$\SI{25.5}{\percent}$\end{tabular}}}}%
  \end{picture}%
\endgroup%
        }
        \caption{\SI{30}{\celsius}}
        \label{fig:atp_2b}
    \end{subfigure}
    \begin{subfigure}[b]{0.3\linewidth}
        \centering
        {%
        \fontsize{10}{11}\selectfont
        \def\svgwidth{1\textwidth}
\begingroup%
  \makeatletter%
  \providecommand\color[2][]{%
    \errmessage{(Inkscape) Color is used for the text in Inkscape, but the package 'color.sty' is not loaded}%
    \renewcommand\color[2][]{}%
  }%
  \providecommand\transparent[1]{%
    \errmessage{(Inkscape) Transparency is used (non-zero) for the text in Inkscape, but the package 'transparent.sty' is not loaded}%
    \renewcommand\transparent[1]{}%
  }%
  \providecommand\rotatebox[2]{#2}%
  \newcommand*\fsize{\dimexpr\f@size pt\relax}%
  \newcommand*\lineheight[1]{\fontsize{\fsize}{#1\fsize}\selectfont}%
  \ifx\svgwidth\undefined%
    \setlength{\unitlength}{170.07872934bp}%
    \ifx\svgscale\undefined%
      \relax%
    \else%
      \setlength{\unitlength}{\unitlength * \real{\svgscale}}%
    \fi%
  \else%
    \setlength{\unitlength}{\svgwidth}%
  \fi%
  \global\let\svgwidth\undefined%
  \global\let\svgscale\undefined%
  \makeatother%
  \begin{picture}(1,0.83333339)%
    \lineheight{1}%
    \setlength\tabcolsep{0pt}%
    \put(0,0){\includegraphics[width=\unitlength,page=1]{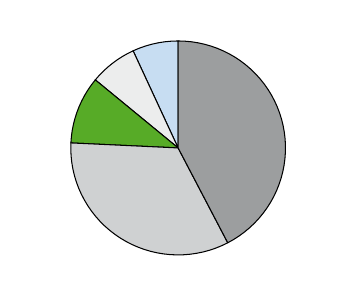}}%
    \put(0.43460143,0.75471232){\color[rgb]{0,0,0}\makebox(0,0)[t]{\lineheight{1.25}\smash{\begin{tabular}[t]{c}$\SI{6.9}{\percent}$\end{tabular}}}}%
    \put(0.29862648,0.68259945){\color[rgb]{0,0,0}\makebox(0,0)[rt]{\lineheight{1.25}\smash{\begin{tabular}[t]{r}$\SI{7.1}{\percent}$\end{tabular}}}}%
    \put(0.18395447,0.53685727){\color[rgb]{0,0,0}\makebox(0,0)[rt]{\lineheight{1.25}\smash{\begin{tabular}[t]{r}$\SI{10.2}{\percent}$\end{tabular}}}}%
    \put(0.82466883,0.48738929){\color[rgb]{0,0,0}\makebox(0,0)[lt]{\lineheight{1.25}\smash{\begin{tabular}[t]{l}$\SI{42.4}{\percent}$\end{tabular}}}}%
    \put(0.27179871,0.12355472){\color[rgb]{0,0,0}\makebox(0,0)[rt]{\lineheight{1.25}\smash{\begin{tabular}[t]{r}$\SI{33.4}{\percent}$\end{tabular}}}}%
  \end{picture}%
\endgroup%
        }%
        \caption{\SI{40}{\celsius}}
        \label{fig:atp_2c}
    \end{subfigure}
    \hfill
    \caption{Simulated share of the individual components in the total auxiliary power consumption of the truck during a \SI{100}{\kilo\meter} \gls{vecto} \gls{lh} drive cycle~\cite{climaFrameworkContractCLIMAC2} under different ambient temperatures and employing a conventional \gls{ems} and \gls{tms}.}
    \label{fig:pies}
\end{figure*}

Besides the \gls{bop} components of the \glspl{fc}, the thermal system can represent a substantial share of the vehicle's auxiliary power demand~\cite{fengPerformanceEnergyconsumptionEvaluation2024}. An initial simulation analysis with a high-fidelity truck model provided by \textit{MAHLE International GmbH} showed the same trend: during \gls{lh} operation, the thermal-system share increased from \SI{13.3}{\percent} at \SI{20}{\celsius} to \SI{42.4}{\percent} at \SI{40}{\celsius} ambient temperature (Fig.~\ref{fig:pies}). This motivates the hypothesis that predictive coordination of \gls{ems} and \gls{tms} can reduce hydrogen consumption by anticipating interactions among cooling demand, \gls{fc} power, and thermal constraints.

\subsection{Management Strategies for Fuel Cell Trucks}\label{subsec:MS}

\subsubsection{Energy Management Strategy}
The \gls{ems} forms the supervisory control layer and determines the power split between the \gls{fc} systems and the battery. The battery is typically treated as a passive buffer that compensates the instantaneous power mismatch on the \gls{hv} bus within its admissible limits. 

The main task of the \gls{ems} is to provide the requested traction power while respecting component constraints, such as admissible power ranges, temperature, and battery \gls{soc} boundaries. At the same time, it aims to (1)~minimize hydrogen consumption, (2)~maintain an appropriate battery \gls{soc}, and (3)~operate the powertrain in a degradation-aware manner to enhance component and vehicle lifetime~\cite{kandidayeniHealthawareEnergyManagement2022}. Consequently, the \gls{ems} continuously balances efficiency, durability, and operating cost.

In current industrial practice, \gls{ems} implementations are predominantly rule-based. These strategies typically allocate power according to heuristic rules, e.g., based on battery \gls{soc} and load demand. Their low computational effort and straightforward real-time implementation make them attractive. However, their heuristic nature generally leads to suboptimal performance. In contrast, optimization-based \gls{ems} approaches enable a systematic treatment of constraints and objectives and can yield near-optimal or optimal solutions. They can be applied either offline using available route information or online, e.g., via \gls{mpc}, to continuously adapt to updated routes and operating conditions~\cite{zheng_energy_2024}.

 Main challenges lie in the objectives of the \gls{ems}, which are inherently conflicting. Low hydrogen consumption, low degradation, thermally stable operation, and high dynamic performance cannot generally be achieved simultaneously. In heavy-duty truck applications, this trade-off is aggravated by strongly varying load demands, vehicle masses, road gradients, and ambient conditions~\cite{kandidayeniHealthawareEnergyManagement2022}.

\subsubsection{Thermal Management Strategy}
The \gls{tms} of an \gls{fc} truck governs the control of all thermal circuits of the \gls{fc} systems. Its purpose is to ensure that all relevant components operate within their admissible, or ideally optimal, temperature ranges while properly accounting for thermal interactions between the subsystems. The \gls{tms} is responsible for dissipating waste heat during operation and for supporting rapid warm-up during cold starts. In doing so, it should ensure sufficient temperature homogeneity and compliance with component temperature limits to preserve vehicle efficiency, performance, and lifetime~\cite{najmi_thermal_2025}. At the same time, the energy demand of thermal auxiliaries, in particular pumps, fans, refrigerant loops, and heating systems, should be minimized to maximize both driving range and overall system efficiency. 

Thermal management of \gls{pem}\gls{fc} systems is still commonly based on classical feedback controllers, particularly PID and rule-based approaches (see Fig.~\ref{fig:tms}). At the same time, \gls{mpc} has become a major research direction for the coordinated control of thermal actuators~\cite{varlesePredictiveFuelCell2025}.
Designing a \gls{tms} for \gls{fc} electric trucks is challenging because, compared with internal combustion engines, \gls{pem}\glspl{fc} operate at lower temperatures and therefore provide a smaller temperature gradient for heat rejection.
Especially in heavy-duty trucks, heat rejection is limited by packaging constraints, radiator size, and available airflow, such that the net power of the \gls{fc} systems must be reduced to avoid overheating. Further, (i)~thermal safety, (ii)~low parasitic power consumption, and (iii)~degradation-aware operation are conflicting objectives~\cite{najmi_thermal_2025}.

\subsection{Trends in Research and Development}\label{subsec:TrendsInRD}

Recent research shows a clear shift from isolated supervisory functions toward coupled energy-thermal control of \gls{fc} powertrains. Early work already demonstrated that aging and thermal behavior of the \gls{fc} system affect the optimal power split and therefore should not be neglected in supervisory control design~\cite{kandidayeniInvestigatingImpactAgeing2020}. More recent contributions extend this view by explicitly embedding thermal states~\cite{jiaNovelEnergyManagement2023} and health-related effects~\cite{jiaHealthconsciousEnergyManagement2025} into \gls{ems} formulations. For heavy-duty applications, the load-thermal coupling becomes particularly relevant. Experimental investigations show that thermal management effort and overall energy consumption vary with operating conditions and ambient temperature~\cite{fengPerformanceEnergyconsumptionEvaluation2024}. In addition, simulation studies for \gls{lh} trucks indicate that conventional cooling-system layouts can require \gls{fc} derating under thermally critical scenarios, so that temperature limits directly constrain the available power~\cite{bosserVerifiedPEMFCHeavyduty2025}. Hence, in \gls{fc} electric trucks, thermal management is not merely an auxiliary function but a performance-limiting contributor to system operation.

Recent contributions can be broadly grouped into three main directions. A first line of work addresses predictive \gls{tms} of the \gls{fc} system itself. In this context, \gls{mpc} has proven beneficial for coordinating cooling actuators and reducing auxiliary power demand under dynamic operating conditions~\cite{varlesePredictiveFuelCell2025,anselmaPredictiveControlFramework2022,sunPEMFuelCell2022}. 
A second line focuses on predictive or hierarchical \gls{ems} for \gls{fc} vehicles, including route-aware formulations and explicit thermal constraints~\cite{fuModelPredictiveControl2025,haubensakRealtimeCapableOptimal2024}.
A third line aims to integrate or cooperatively optimize \gls{ems} and \gls{tms}. Such coupled approaches have recently been demonstrated for buses using reinforcement learning~\cite{gaoCooperativeEnergyManagement2025}, low-temperature operation employing dynamic programming~\cite{jiangCooperativeOptimalEnergyThermal2025}, and heavy-duty trucks using fuzzy control structures~\cite{juIntegratedOptimizationEnergy2025}.

Despite this progress, a gap remains in the online predictive coordination of energy and thermal management for heavy-duty \gls{fc} trucks. Existing approaches either (1)~focus on only one supervisory function, (2)~rely on non-predictive supervisory structures, (3)~employ offline optimization, or (4)~provide only limited or unidirectional predictive coordination between energy and thermal management. 
This leaves open the question of how a modular yet predictively coupled supervisory architecture can coordinate \gls{fc} power split and thermal actuation while explicitly accounting for stack temperature, thermal auxiliaries, battery support, and mission-dependent traction demand.
\section{Mutually-Informed Predictive Thermal-Energy Management Strategy}\label{sec:2_IEaTM}
In this section, we outline how \Gls{mpc} provides a framework to address the challenges associated with both \gls{ems} and \gls{tms}. We introduce the control-oriented modeling of the overall system, present the underlying principle of predictive control, and describe the proposed coupling architecture of the \gls{miptems}. In contrast to a monolithic integrated controller, the proposed architecture retains separate \gls{ems} and \gls{tms} optimization problems and couples them through a bidirectional exchange of predicted trajectories.

\subsection{Control-Oriented Modeling}\label{subsec:Modeling}

The vehicle model determines the required electric motor power according to
\begin{equation}
    P_\mathrm{m,el} = P_\mathrm{w} \, \eta_\mathrm{m}^{\mathrm{sign}\left(-P_\mathrm{w}\right)}.
\end{equation}
Here, $\eta_\mathrm{m}$ is the motor efficiency, and the wheel power $P_\mathrm{w}$ depends on the vehicle mass $m_\mathrm{v}$, velocity $v_\mathrm{v}$, acceleration $a_\mathrm{v}$, and the overall resistance force $F_\mathrm{res}$ acting on the vehicle,
\begin{equation}
    P_\mathrm{w} = \left( m_\mathrm{v} a_\mathrm{v} + F_\mathrm{res}\left(v_\mathrm{v},m_\mathrm{v},s_\mathrm{r} \right)\right) v_\mathrm{v},
\end{equation}
where $F_\mathrm{res}$ also depends on the road slope~$s_\mathrm{r}$.

\begin{figure}[!ht] 
    \centering
    \begin{subfigure}[b]{\linewidth}
        \centering
        {%
        \fontsize{10}{11}\selectfont
        \def\svgwidth{0.85\textwidth}
        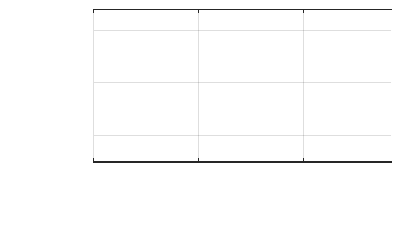%
        }%
        \caption{}
        \label{fig:eff_fc}
    \end{subfigure}
    \centering
    \begin{subfigure}[b]{\linewidth}
        \centering
        {%
        \fontsize{10}{11}\selectfont
        \def\svgwidth{0.85\textwidth}
        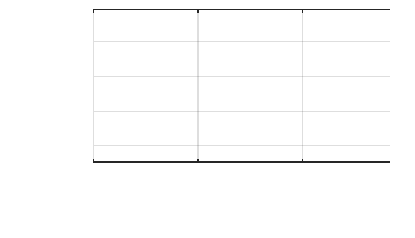%
        }%
        \caption{}
        \label{fig:eff_sys}
    \end{subfigure}
    \begin{subfigure}[b]{\linewidth}
        \centering
        {%
        \fontsize{10}{11}\selectfont
        \centering
        \begin{circuitikz}[european resistors, european voltages, straight voltages]
          \draw (0,0) to[V,l_=$U_{\mathrm{OCV}}(\mathrm{SoC})$] (0,1.75)
                    to[R,l=$R_0$] (2,1.75) coordinate (nR);
        
          \coordinate (nTop) at (2.25,1.75); 
          \draw (nR) -- (nTop);
          
          \coordinate (I1) at (1.55,1.75); 
          \coordinate (I2) at (2.25,1.75); 
          \draw (I1) to[short, i>^=$I_\mathrm{b}$] (I2);
        
          \node[circ] at (nTop) {};
        
          \coordinate (nJoin) at (4.25,1.75); 
        
          \draw (nTop) -- ++(0,0.6) 
                to[R,l=$R_1$] ++(2,0) 
                -- (nJoin);
        
          \draw (nTop) -- ++(0,-0.6) 
                to[C,l^=$C_1$] ++(2,0) 
                -- (nJoin);
        
          \node[circ] at (nJoin) {};
        
          \draw (nJoin) to[short,-o] ++(0.5,0) node[ocirc,label={[above]{$+$}}](plus){};
        
          \draw (0,0) -- (plus |- 0,0) 
                node[ocirc,label={[below=0.15]{$-$}}](minus){};
        
          \draw (plus) to[open,v=$U_\mathrm{b}$] (minus); 
          \draw (2.25,0.6) to[open,v=$U_\mathrm{RC}$] (4.25,0.6); 
        \end{circuitikz}
        }%
        \caption{}
        \label{fig:bat}
    \end{subfigure}
    \caption{Identified from simulation data: \subref{fig:eff_fc} \gls{fc} stack efficiency $\eta_\mathrm{FC}$, \subref{fig:eff_sys} \gls{fc} system efficiency $\eta_\mathrm{sys}$, and \subref{fig:bat} the first-order Thevenin equivalent circuit of the battery.}
    \label{fig:atp_3}
\end{figure}

We approximate the hydrogen consumption of each \gls{fc} by using the lower heating value of hydrogen~$LHV_\mathrm{H\textsubscript{2}}$ and the \gls{fc} power $P_\mathrm{FC}$ by 
\begin{equation}
    \dot{m}^\mathrm{H\textsubscript{2}}_\mathrm{FC} = \frac{{P_{\mathrm{FC}}}}{\mathrm{LHV}_{\mathrm{H\textsubscript{2}}} \eta_\mathrm{FC}},
\end{equation}
and the auxiliary \gls{bop} power by
\begin{equation}
    P_{\mathrm{FCS,aux}} = \left(1 - \eta_\mathrm{sys}\right) {P_{\mathrm{FC}}}.
\end{equation}
The stack efficiency $\eta_\mathrm{FC}$ and system efficiency $\eta_\mathrm{sys}$ are identified from data and stored in lookup tables (Fig. \ref{fig:eff_fc} and \ref{fig:eff_sys}). The overall efficiency of an \gls{fc} system is given by
\begin{equation}
    \eta_\mathrm{FCS} = \eta_\mathrm{FC}\eta_\mathrm{sys}.
\end{equation}

The battery model employs a first-order Thevenin equivalent circuit (Fig.~\ref{fig:bat}), which consists of an internal resistance $R_0$ and an RC element comprising $R_1$ and $C_1$, connected in series with a \gls{soc}-dependent voltage source $U_{\mathrm{OCV}}(SoC)$. The dynamics of the voltage across the RC element and of the \gls{soc} are described by
\begin{align}
    \dot{U}_\mathrm{RC} &= -\frac{U_\mathrm{RC}}{R_1 C_1} + \frac{I_\mathrm{b}}{C_1}, \\
    \dot{SoC} &= -\frac{I_\mathrm{b}}{Q_\mathrm{nom}}.
\end{align}
Here, $I_\mathrm{b}$ denotes the battery current and $Q_\mathrm{nom}$ the nominal battery capacity.

The thermal system is modeled by a set of ordinary nonlinear differential equations
\begin{align}
    \dot{T}_\mathrm{rad} &= \frac{1}{{C}_\mathrm{rad}} \left( -\dot{Q}_{\mathrm{air}} + {c}_\mathrm{p,c} \dot{m}_\mathrm{c,rad} \left(T_\mathrm{c,FCout} - T_\mathrm{rad}\right) \right) \\
    \dot{T}_\mathrm{FC1} &= \frac{1}{{C}_\mathrm{FC}} \left( \dot{Q}_{\mathrm{FC1}} - {c}_\mathrm{p,c} \dot{m}_\mathrm{c,FC1} \left(T_\mathrm{FC1} - T_\mathrm{c,FCin}\right) \right) \\
    \dot{T}_\mathrm{FC2} &= \frac{1}{C_\mathrm{FC}} \left( \dot{Q}_{\mathrm{FC2}} - {c}_\mathrm{p,c} \dot{m}_\mathrm{c,FC2} \left(T_\mathrm{FC2} - T_\mathrm{c,FCin}\right) \right)
\end{align}
describing the temperature of the high-temperature radiator $T_\mathrm{rad}$, and the \glspl{fc} $T_\mathrm{FC1}$ and $T_\mathrm{FC2}$, respectively. 
The coolant temperatures at the inlet and outlet of the \glspl{fc} are denoted by $T_\mathrm{c,FCin}$ and $T_\mathrm{c,FCout}$, respectively. 
Here, $\dot{Q}_\mathrm{air}$ denotes the heat flow associated with the air mass flow through the radiator which is a function of the truck velocity~$v_\mathrm{v}$ and the fan speed~$n_\mathrm{fan}$, while $\dot{Q}_{\mathrm{FC1}}$ and $\dot{Q}_{\mathrm{FC2}}$ represent the heat input from the \glspl{fc}. 
The coolant mass flows through the radiator and the \glspl{fc} are denoted by $\dot{m}_\mathrm{c,rad}$, $\dot{m}_\mathrm{c,FC1}$, and $\dot{m}_\mathrm{c,FC2}$, respectively. For the coolant mass flow, we assume equal distribution $\dot{m}_\mathrm{pump} = 2\dot{m}_\mathrm{c,FC}$ for the \glspl{fc}.
Furthermore, ${c}_\mathrm{p,c}$ denotes the specific heat capacity of the coolant, whereas ${C}_\mathrm{rad}$ and ${C}_\mathrm{FC}$ represent the thermal capacities of the radiator and the \glspl{fc}, respectively. 
The electric fan power $P_\mathrm{fan}$ and the pump power $P_\mathrm{pump}$ are calculated as functions of $n_\mathrm{fan}$ and $\dot{m}_\mathrm{pump}$.

Overall, the battery power results from the power balance at the \gls{hv} bus as
\begin{equation}
    P_\mathrm{b} = P_\mathrm{FC1} + P_\mathrm{FC2} - P_\mathrm{FC1,aux} - P_\mathrm{FC2,aux} - P_\mathrm{m,el} - P_\mathrm{fan} - P_\mathrm{pump}.
\end{equation}

\subsection{Predictive Coordination \& Optimization}\label{subsec:MPR}

\Gls{mpc} is a control strategy in which the future system behavior is predicted over a finite horizon~$N$ using a dynamic model of the plant~$\V{f}(\cdot)$. Based on these predictions, an optimization problem is solved online at each sampling instant~$k$ to determine a sequence of control inputs that minimizes a cost function, representing the control objectives, while respecting all relevant constraints. Only the first element of the optimized input sequence is applied to the system, after which the optimization is repeated at the next sampling instant $k+1$ using updated measurements. This receding-horizon principle enables \gls{mpc} to account explicitly for multivariable interactions, system constraints, and anticipated future disturbances or route-dependent operating conditions.

\begin{figure}[!ht]
    \centering
    {%
    \fontsize{10}{11}\selectfont
    \def\svgwidth{0.85\linewidth}
    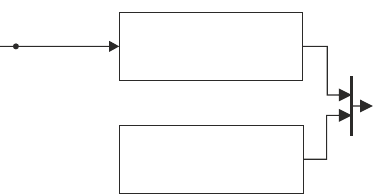%
    }%
    \caption{Information exchange and coupling structure of the \gls{miptems}.}
    \label{fig:controlstructure_new}
\end{figure}

Both the predictive \gls{ems} and \gls{tms} receive the measured vehicle states and the available route information~$\V{y}_\mathrm{m}$ from the truck. The two strategies are coupled by passing the predicted \gls{fc} power trajectories over the prediction horizon, $\V{P}_\mathrm{FC1}^\mathrm{pred}$ and $\V{P}_\mathrm{FC2}^\mathrm{pred}$, from the \gls{ems} to the \gls{tms}.
The \gls{tms} exploits this information since the thermal load of the system and the reference values for the temperature spread across the \glspl{fc} $\Delta T_\mathrm{FC}^\mathrm{ref}$ and inlet temperature $T_\mathrm{FC,in}^\mathrm{ref}$ both depend on the requested \gls{fc} power. 
In return, the \gls{tms} provides the predicted auxiliary powers of the fan and pump, $\V{P}_\mathrm{fan}^\mathrm{pred}$ and $\V{P}_\mathrm{pump}^\mathrm{pred}$, to the \gls{ems} for the subsequent optimization step. Finally, the optimal control inputs of the \gls{ems}, $\V{u}_\mathrm{EMS}^*$, and \gls{tms}, $\V{u}_\mathrm{TMS}^*$, are passed to the vehicle (Fig.~\ref{fig:controlstructure_new}).

This bidirectional trajectory exchange constitutes the core of \gls{miptems}. The \gls{ems} anticipates the thermal auxiliary demand induced by future cooling actions, while the \gls{tms} anticipates the future thermal loads induced by the requested \gls{fc} power.
Following the classification of distributed and hierarchical \gls{mpc} architectures, the proposed structure can be interpreted as a non-iterative, independent distributed predictive control architecture~~\cite{scattoliniArchitecturesDistributedHierarchical2009}. 

For the \gls{ems}, we implement an adapted model predictive minimum consumption strategy. The cost function penalizes (1)~the deviation of the \gls{soc} from its reference value~$SoC_\mathrm{ref} = \SI{50}{\percent}$, (2)~the deviation of the combined efficiency of the parallel \gls{fc} systems~$\eta_{\mathrm{tot}}=\eta_\mathrm{FCS1}\|\eta_\mathrm{FCS2}$ from the maximum achievable efficiency~$\eta_{\mathrm{max}}$, and (3)~changes in the requested \gls{fc} powers~$\Delta\V{P}_\mathrm{FC}$. The trade-off between the different objectives is governed by the weights $Q_\mathrm{SoC}$, $Q_\eta$, and $\M{S}_\mathrm{P}$. This yields the nonlinear program (NLP) for the energy management.\glsunset{nlp}

\begingroup\footnotesize
\begin{argmini*}|l|[3]
{\V{u}(\cdot),\V{x}(\cdot)} { \sum_{k=0}^{N-1} \norm{ SoC_\mathrm{ref} - SoC_k}^2_{{Q_\mathrm{SoC}} } }{}{\V{P}_\mathrm{FC}^*=}
\breakObjective{+ \norm{ \eta_{\mathrm{max}} - \eta_{\mathrm{tot},k} }^2_{{Q_\eta}} + \norm{ \Delta\V{P}_{\mathrm{FC},k} }^2_{\M{S}_\mathrm{P}} }
\addConstraint{ \V{x}_{\mathrm{EMS},k+1} = \mathrm{EE}\!\left(\V{f}_\mathrm{EMS}\!\left(\V{x}_{\mathrm{EMS},k},\V{u}_{\mathrm{EMS},k},\V{d}_{\mathrm{EMS},k}\right),\Delta t\right) }
\addConstraint{ \SI{15}{\kilo\watt} \leq \V{P}_{\mathrm{FC},k} \leq \SI{140}{\kilo\watt}  } 
\addConstraint{ \SI{-25}{\kilo\watt\per\second}  \leq \Delta\V{P}_{\mathrm{FC},k}/\Delta t \leq \SI{25}{\kilo\watt\per\second} } 
\addConstraint{ \SI{30}{\percent} \leq SoC_k \leq \SI{90}{\percent}. } 
\end{argmini*}
\endgroup
{\footnotesize\noindent The NLP for energy management.\par}

The \gls{mpc} explicitly accounts for the constraints on $\V{P}_\mathrm{FC}$, $\Delta\V{P}_\mathrm{FC}$, and $SoC$, where the latter is softened by means of a slack variable in order to guarantee feasibility of the \gls{nlp}. 
The battery dynamics and hydrogen consumption are captured by the prediction model~$\V{f}_\mathrm{EMS}(\cdot)$, which is employed using the explicit Euler method (EE) with time step~$\Delta t$. The control input is given by
\begin{equation}
    \V{u}_\mathrm{EMS} = \V{P}_\mathrm{FC} = \left[P_\mathrm{FC1} \quad P_\mathrm{FC2} \right]^\top,
\end{equation}
the state vector is defined as
\begin{equation}
    \V{x}_\mathrm{EMS} = \left[m^\mathrm{H\textsubscript{2}}_\mathrm{FC1} \quad m^\mathrm{H\textsubscript{2}}_\mathrm{FC2} \quad SoC \quad U_\mathrm{RC} \right]^\top,
\end{equation}
and the disturbance vector is given by
\begin{equation}
    \V{d}_\mathrm{EMS} = \left[v_\mathrm{v} \quad a_\mathrm{v} \quad s_\mathrm{r} \quad P_\mathrm{fan}^\mathrm{pred} \quad P_\mathrm{pump}^\mathrm{pred} \right]^\top.
\end{equation}
Here, $\V{d}_\mathrm{EMS}$ contains the available route information as well as the predicted thermal auxiliary powers $P_\mathrm{fan}^\mathrm{pred}$ and $P_\mathrm{pump}^\mathrm{pred}$, which are computed by the \gls{tms} and provided to the \gls{ems}.

The \gls{tms} penalizes (1)~deviations of the temperature spread of the \glspl{fc} $\Delta T_\mathrm{FC}$ from its reference value $\Delta T_\mathrm{FC}^\mathrm{ref}$, (2)~deviations of the \gls{fc} inlet temperature $T_\mathrm{FC,in}$ from its reference value $T_\mathrm{FC,in}^\mathrm{ref}$, (3)~the auxiliary powers $P_\mathrm{fan}$ and $P_\mathrm{pump}$, and (4)~changes in the requested control inputs. Both thermal reference values depend on $P_\mathrm{FC}$. The weights $Q_\mathrm{\Delta T}$, $Q_\mathrm{T}$, $Q_\mathrm{P}$, and $\M{S}_\mathrm{T}$ determine the trade-off between these objectives. We compute the optimal control inputs by solving the NLP for the thermal management.

\begingroup\footnotesize
\begin{argmini*}|l|[3]
{\V{u}(\cdot),\V{x}(\cdot)}{\sum_{k=0}^{N-1}\norm{\Delta T_{\mathrm{FC},k}^\mathrm{ref}-\Delta T_{\mathrm{FC},k}}^2_{Q_\mathrm{\Delta T}}}{}{\left[n_\mathrm{fan}^*,\dot{m}_\mathrm{pump}^*\right]=}
\breakObjective{\begin{aligned}[t]&+\norm{T_{\mathrm{FC,in},k}^\mathrm{ref}-T_{\mathrm{FC,in},k}}^2_{Q_\mathrm{T}}\\&+\norm{P_{\mathrm{fan},k}+P_{\mathrm{pump},k}}^2_{Q_\mathrm{P}}+\norm{\Delta\V{u}_k}^2_{\M{S}_\mathrm{T}}\end{aligned}}
\addConstraint{ \V{x}_{\mathrm{TMS},k+1} = \mathrm{EE}\!\left(\V{f}_\mathrm{TMS}\!\left(\V{x}_{\mathrm{TMS},k},\V{u}_{\mathrm{TMS},k},\V{d}_{\mathrm{TMS},k}\right),\Delta t\right) }
\addConstraint{ \SI{100}{\per\minute} \leq n_{\mathrm{fan},k} \leq \SI{2750}{\per\minute} } 
\addConstraint{ \SI{0}{\kilogram\per\second} \leq \dot{m}_{\mathrm{pump},k} \leq \SI{10}{\kilogram\per\second} } 
\addConstraint{ \SI{-100}{\per\minute\per\second}  \leq \Delta n_{\mathrm{fan},k} / \Delta t \leq \SI{100}{\per\minute\per\second}} 
\addConstraint{ \SI{-0.2}{\kilogram\per\second\squared} \leq \Delta \dot{m}_{\mathrm{pump},k} / \Delta t \leq \SI{0.2}{\kilogram\per\second\squared}} 
\addConstraint{ T_{\mathrm{FC1},k} \leq \SI{87}{\celsius},\quad T_{\mathrm{FC2},k} \leq \SI{87}{\celsius}. } 
\end{argmini*}
\endgroup
{\footnotesize\noindent The NLP for thermal management.\par}

As in the \gls{ems}, the \gls{tms} explicitly accounts for both the absolute and the rate constraints on the control inputs, represented by $\Delta \V{u}$. In addition, it ensures that $T_\mathrm{FC}$ remains below the upper temperature limit of \SI{87}{\celsius} for both \glspl{fc}. We likewise soften the temperature constraints using slack variables to ensure feasibility of the \gls{nlp}. The \gls{mpc} captures the thermal system dynamics by means of the prediction model $\V{f}_\mathrm{TMS}$, where the control input is defined as
\begin{equation}
    \V{u}_\mathrm{TMS} = \left[n_\mathrm{fan} \quad \dot{m}_\mathrm{pump} \right]^\top,
\end{equation}
the state vector is given by
\begin{equation}
    \V{x}_\mathrm{TMS} = \left[T_\mathrm{FC1} \quad T_\mathrm{FC2} \quad T_\mathrm{rad} \right]^\top,
\end{equation}
and the disturbance vector is defined as
\begin{equation}
    \V{d}_\mathrm{TMS} = \left[v_\mathrm{v} \quad T_\mathrm{amb} \quad P_\mathrm{FC1}^\mathrm{pred} \quad P_\mathrm{FC2}^\mathrm{pred} \right]^\top.
\end{equation}
Here, the \gls{tms} uses the available route information, represented by the vehicle velocity $v_\mathrm{v}$ and the ambient temperature $T_\mathrm{amb}$, as well as the predicted \gls{fc} power trajectories over the prediction horizon, where the latter are provided by the \gls{ems}.
\section{Conclusion and Outlook}\label{sec:3_Conclusion} 

Part~I of this two-part contribution establishes the basis for coordinated energy and thermal management in fuel cell electric trucks by formulating the coupled control problem and introducing the proposed \gls{miptems}. The considered dual stack vehicle and thermal-system architecture, together with a review of current approaches, motivate the need for modular online strategies with bidirectional predictive coordination. \Gls{miptems} addresses this gap by retaining separate predictive \gls{ems} and \gls{tms} optimization problems and coupling them through predicted \gls{fc} power and thermal auxiliary-load trajectories. Control-oriented models and constrained optimization problems define both strategies and their interaction. Part~II evaluates \gls{miptems} in a high-fidelity vehicle simulation against a conventional strategy and a literature-derived predictive benchmark and investigates the effects of operating conditions, route-preview availability, and objective weighting.
\section*{Acknowledgment}\label{sec:Acknowledgment}
This work was supported by the Federal Ministry for Economic Affairs and Energy under the grant number 03EN5037C. The authors are responsible for the content of this publication.
 
\section*{Declaration of Generative AI and AI-assisted Technologies in the Writing Process}\label{sec:AI}
During the preparation of this work, the authors used ChatGPT (OpenAI, GPT-5.6 Sol) to improve the readability and language of the manuscript. After using this tool, the authors reviewed and edited the content as needed and take full responsibility and accountability for the content of the publication.

\bibliographystyle{IEEEtran}
\bibliography{references}

@IEEEtranBSTCTL{BSTcontrol,
  CTLdash_repeated_names = "no",
  CTLuse_url = "no"
}

@techreport{climaFrameworkContractCLIMAC2,
  title = {{VECTO} {Tool} {Development}: {Completion} of {Methodology} to                  {Simulate} {Heavy} {Duty} {Vehicles}' {Fuel} {Consumption} and {CO2} {Emissions}},
  author = {Rexeis, Martin and Quaritsch, Markus and Hausberger, Stefan and Silberholz, G{\'e}rard and Kies, Antonius and Steven, Heinz and Gosch{\"u}tz, Martin and Vermeulen, Robin},
  year = 2017,
  month = oct,
  number = {I 15/17/Rex EM-I 2013/08 1670},
  institution = {European Commission, Directorate-General for Climate Action},
  langid = {english},
  language = {en}
}

@article{fuModelPredictiveControl2025,
  title = {Model predictive control with thermal constraints for fuel cell hybrid electric vehicle based on speed prediction},
  volume = {46},
  issn = {0143-2087, 1099-1514},
  url = {https://onlinelibrary.wiley.com/doi/10.1002/oca.3197},
  doi = {10.1002/oca.3197},
  pages = {28--43},
  number = {1},
  journaltitle = {Optimal Control Applications and Methods},
  shortjournal = {Optim Control Appl Methods},
  author = {Fu, Jiangtao and Fan, Bo and Fu, Zhumu and Song, Shuzhong},
  urldate = {2026-08-04},
  date = {2025-01},
  langid = {english},
  journal = {Optimal Control Applications and Methods},
  year = {2025},
  month = jan,
  language = {en}
}

@article{najmi_thermal_2025,
  title = {Thermal management of fuel cell-battery electric vehicles: {Challenges} and solutions},
  volume = {387},
  issn = {0306-2619},
  url = {https://linkinghub.elsevier.com/retrieve/pii/S0306261925003654},
  doi = {10.1016/j.apenergy.2025.125635},
  shorttitle = {Thermal management of fuel cell-battery electric vehicles},
  pages = {125635},
  journaltitle = {Applied Energy},
  author = {Najmi, Aezid-Ul-Hassan and Wahab, Abdul and Prakash, Rohith and Schopen, Oliver and Esch, Thomas and Shabani, Bahman},
  urldate = {2025-07-08},
  date = {2025-06},
  langid = {english},
  journal = {Applied Energy},
  year = {2025},
  month = jun,
  language = {en}
}

@article{zheng_energy_2024,
  title = {An energy management strategy for fuel-cell hybrid electric vehicles based on model predictive control with a variable time domain},
  volume = {312},
  issn = {03605442},
  url = {https://linkinghub.elsevier.com/retrieve/pii/S0360544224033206},
  doi = {10.1016/j.energy.2024.133544},
  pages = {133544},
  journaltitle = {Energy},
  author = {Zheng, Weiguang and Ma, Mengcheng and Xu, Enyong and Huang, Qibai},
  urldate = {2025-03-18},
  date = {2024-12},
  langid = {english},
  journal = {Energy},
  year = {2024},
  month = dec,
  language = {en}
}

@article{scattoliniArchitecturesDistributedHierarchical2009,
  title = {Architectures for distributed and hierarchical {Model} {Predictive} {Control} – {A} review},
  volume = {19},
  rights = {https://www.elsevier.com/tdm/userlicense/1.0/},
  issn = {09591524},
  url = {https://linkinghub.elsevier.com/retrieve/pii/S0959152409000353},
  doi = {10.1016/j.jprocont.2009.02.003},
  pages = {723--731},
  number = {5},
  journaltitle = {Journal of Process Control},
  shortjournal = {Journal of Process Control},
  author = {Scattolini, Riccardo},
  urldate = {2026-05-26},
  date = {2009-05},
  langid = {english},
  journal = {Journal of Process Control},
  year = {2009},
  month = may,
  language = {en}
}

@article{kandidayeniHealthawareEnergyManagement2022,
  title = {Towards health-aware energy management strategies in fuel cell hybrid electric vehicles: {A} review},
  volume = {47},
  issn = {0360-3199},
  url = {https://www.sciencedirect.com/science/article/pii/S0360319922001240},
  doi = {10.1016/j.ijhydene.2022.01.064},
  shorttitle = {Towards health-aware energy management strategies in fuel cell hybrid electric vehicles},
  pages = {10021--10043},
  number = {17},
  journaltitle = {International Journal of Hydrogen Energy},
  shortjournal = {International Journal of Hydrogen Energy},
  author = {Kandidayeni, M. and Trovão, J. P. and Soleymani, M. and Boulon, L.},
  urldate = {2026-04-03},
  date = {2022-02-26},
  journal = {International Journal of Hydrogen Energy},
  year = {2022},
  month = feb
}

@misc{cellcentricgmbh&cokgEuropapremiereAufIAA2024,
  title = {Europapremiere auf der {IAA} {Transportation}},
  url = {https://www.cellcentric.net/news/europapremiere-auf-der-iaa-transportation},
  type = {Press Release},
  author = {{cellcentric GmbH \& Co KG}},
  urldate = {2026-04-03},
  date = {2024-09-16},
  year = {2024},
  month = sep,
  language = {Deutsch}
}

@article{qiuProgressChallengesMultistack2023,
  title = {Progress and challenges in multi-stack fuel cell system for high power applications: {Architecture} and energy management},
  volume = {2},
  issn = {27731537},
  url = {https://linkinghub.elsevier.com/retrieve/pii/S277315372300004X},
  doi = {10.1016/j.geits.2023.100068},
  shorttitle = {Progress and challenges in multi-stack fuel cell system for high power applications},
  pages = {100068},
  number = {2},
  journaltitle = {Green Energy and Intelligent Transportation},
  shortjournal = {Green Energy and Intelligent Transportation},
  author = {Qiu, Yuqi and Zeng, Tao and Zhang, Caizhi and Wang, Gucheng and Wang, Yaxiong and Hu, Zhiguang and {Meng Yan} and Wei, Zhongbao},
  urldate = {2026-04-03},
  date = {2023-04},
  langid = {english},
  journal = {Green Energy and Intelligent Transportation},
  year = {2023},
  month = apr,
  language = {en}
}

@misc{hyundaimotorcompanyXCIENTFuelCell2025,
  title = {{XCIENT} {Fuel} {Cell} {Truck} {Digital} {Catalog}},
  url = {http://ecv.hyundai.com},
  author = {{Hyundai Motor Company}},
  urldate = {2026-04-03},
  date = {2025},
  year = {2025}
}

@misc{DaimlerTruckPresents2026,
  title = {Daimler {Truck} presents {Mercedes}-{Benz} {NextGenH2} {Truck} with small-series production planned from end of 2026},
  url = {https://www.daimlertruck.com/en/newsroom/pressrelease/daimler-truck-presents-mercedes-benz-nextgenh2-truck-with-small-series-production-planned-from-end-of-2026-53330597},
  titleaddon = {Brands \& Products},
  type = {Daimler Truck},
  urldate = {2026-04-03},
  date = {2026-01-26},
  year = {2026},
  month = jan,
  journal = {Brands \& Products},
  language = {English}
}

@article{kandidayeniInvestigatingImpactAgeing2020,
  title = {Investigating the impact of ageing and thermal management of a fuel cell system on energy management strategies},
  volume = {274},
  issn = {03062619},
  url = {https://linkinghub.elsevier.com/retrieve/pii/S0306261920308059},
  doi = {10.1016/j.apenergy.2020.115293},
  pages = {115293},
  journaltitle = {Applied Energy},
  shortjournal = {Applied Energy},
  author = {Kandidayeni, M. and Macias, A. and Boulon, L. and Kelouwani, S.},
  urldate = {2026-03-13},
  date = {2020-09},
  langid = {english},
  journal = {Applied Energy},
  year = {2020},
  month = sep,
  language = {en}
}

@unpublished{mahleaftermarketgmbhThermalManagementElectric,
  location = {Pragstraße 26–46, 70376 Stuttgart/Germany},
  title = {Thermal management in electric and hybrid vehicles},
  author = {{MAHLE Aftermarket GmbH}},
  address = {Pragstraße 26–46, 70376 Stuttgart/Germany}
}

@article{haubensakRealtimeCapableOptimal2024,
  title = {Towards real-time capable optimal control for fuel cell vehicles using hierarchical economic {MPC}},
  volume = {366},
  issn = {03062619},
  url = {https://linkinghub.elsevier.com/retrieve/pii/S0306261924006068},
  doi = {10.1016/j.apenergy.2024.123223},
  pages = {123223},
  journaltitle = {Applied Energy},
  shortjournal = {Applied Energy},
  author = {Haubensak, Lukas and Strahl, Stephan and Braun, Jochen and Faulwasser, Timm},
  urldate = {2026-03-27},
  date = {2024-07},
  langid = {english},
  journal = {Applied Energy},
  year = {2024},
  month = jul,
  language = {en}
}

@article{varlesePredictiveFuelCell2025,
  title = {Predictive fuel cell thermal management for fuel cell electric tractors},
  volume = {268},
  issn = {13594311},
  url = {https://linkinghub.elsevier.com/retrieve/pii/S1359431125004260},
  doi = {10.1016/j.applthermaleng.2025.125835},
  pages = {125835},
  journaltitle = {Applied Thermal Engineering},
  shortjournal = {Applied Thermal Engineering},
  author = {Varlese, Christian and Haslinger, Maximilian and Junger, Christian and Konrad, Johannes and Krizan, Rudolf and Hametner, Christoph and Hofmann, Peter},
  urldate = {2026-03-27},
  date = {2025-06},
  langid = {english},
  journal = {Applied Thermal Engineering},
  year = {2025},
  month = jun,
  language = {en}
}

@inproceedings{jiangCooperativeOptimalEnergyThermal2025,
  location = {Qingdao, China},
  title = {Cooperative {Optimal} {Energy}-{Thermal} {Management} for {Fuel} {Cell} {Hybrid} {Electric} {Vehicles} {Under} {Low}-{Temperature} {Environment}},
  rights = {https://doi.org/10.15223/policy-029},
  isbn = {979-8-3315-6906-8},
  url = {https://ieeexplore.ieee.org/document/11348184/},
  doi = {10.1109/CVCI66304.2025.11348184},
  pages = {1--6},
  booktitle = {2025 9th {CAA} International Conference on Vehicular Control and Intelligence ({CVCI})},
  publisher = {{IEEE}},
  author = {Jiang, Weihai and Li, Zhanhong and Li, Cheng and Zhu, Zhongwen and Sang, Xuan},
  urldate = {2026-03-27},
  date = {2025-10-24},
  langid = {english},
  address = {Qingdao, China},
  year = {2025},
  month = oct,
  language = {en}
}

@article{gaoCooperativeEnergyManagement2025,
  title = {Cooperative energy management and fuel cell thermal management of fuel cell hybrid electric buses via multi-agent reinforcement learning},
  volume = {337},
  issn = {03605442},
  url = {https://linkinghub.elsevier.com/retrieve/pii/S0360544225041763},
  doi = {10.1016/j.energy.2025.138534},
  pages = {138534},
  journaltitle = {Energy},
  shortjournal = {Energy},
  author = {Gao, Sichen and Ju, Fei and Zhuang, Weichao and Wang, Qun and Zong, Yuhua and Wang, Liangmo},
  urldate = {2026-03-27},
  date = {2025-11},
  langid = {english},
  journal = {Energy},
  year = {2025},
  month = nov,
  language = {en}
}

@article{jiaNovelEnergyManagement2023,
  title = {A novel energy management strategy for hybrid electric bus with fuel cell health and battery thermal- and health-constrained awareness},
  volume = {271},
  issn = {03605442},
  url = {https://linkinghub.elsevier.com/retrieve/pii/S0360544223004991},
  doi = {10.1016/j.energy.2023.127105},
  pages = {127105},
  journaltitle = {Energy},
  shortjournal = {Energy},
  author = {Jia, Chunchun and Zhou, Jiaming and He, Hongwen and Li, Jianwei and Wei, Zhongbao and Li, Kunang and Shi, Man},
  urldate = {2026-03-27},
  date = {2023-05},
  langid = {english},
  journal = {Energy},
  year = {2023},
  month = may,
  language = {en}
}

@inproceedings{sunPEMFuelCell2022,
  location = {Shanghai, China},
  title = {{PEM} {Fuel} {Cell} {Thermal} {Management} {Strategy} {Based} on {Multi}-model {Predictive} {Control}},
  rights = {https://doi.org/10.15223/policy-029},
  isbn = {978-1-6654-5066-9},
  url = {https://ieeexplore.ieee.org/document/9949807/},
  doi = {10.1109/ICPSAsia55496.2022.9949807},
  pages = {625--630},
  booktitle = {2022 {IEEE}/{IAS} Industrial and Commercial Power System Asia (I\&{CPS} Asia)},
  publisher = {{IEEE}},
  author = {Sun, Zhendong and Chen, Zonghai and Wang, Yujie and Yuan, Hongyan},
  urldate = {2026-03-13},
  date = {2022-07-08},
  langid = {english},
  address = {Shanghai, China},
  year = {2022},
  month = jul,
  language = {en}
}

@article{anselmaPredictiveControlFramework2022,
  title = {Predictive {Control} {Framework} for {Thermal} {Management} of {Automotive} {Fuel} {Cell} {Systems} at {High} {Ambient} {Temperatures}},
  volume = {55},
  issn = {24058963},
  url = {https://linkinghub.elsevier.com/retrieve/pii/S2405896322023321},
  doi = {10.1016/j.ifacol.2022.10.300},
  pages = {298--303},
  number = {24},
  journaltitle = {{IFAC}-{PapersOnLine}},
  shortjournal = {{IFAC}-{PapersOnLine}},
  author = {Anselma, Pier Giuseppe and Luciani, Sara and Tonoli, Andrea},
  urldate = {2026-03-13},
  date = {2022},
  langid = {english},
  journal = {{IFAC}-{PapersOnLine}},
  year = {2022},
  language = {en}
}

@article{bosserVerifiedPEMFCHeavyduty2025,
  title = {Verified {PEMFC} heavy-duty long-haul truck vehicle model with thermal management limitations of conventional cooling systems},
  volume = {280},
  issn = {13594311},
  url = {https://linkinghub.elsevier.com/retrieve/pii/S1359431125026171},
  doi = {10.1016/j.applthermaleng.2025.128025},
  pages = {128025},
  journaltitle = {Applied Thermal Engineering},
  shortjournal = {Applied Thermal Engineering},
  author = {Boßer, Christian and Sedarsky, David},
  urldate = {2026-03-13},
  date = {2025-12},
  langid = {english},
  journal = {Applied Thermal Engineering},
  year = {2025},
  month = dec,
  language = {en}
}

@article{fengPerformanceEnergyconsumptionEvaluation2024,
  title = {Performance and energy-consumption evaluation of fuel-cell hybrid heavy-duty truck based on energy flow and thermal-management characteristics experiment under different driving conditions},
  volume = {321},
  issn = {01968904},
  url = {https://linkinghub.elsevier.com/retrieve/pii/S0196890424010252},
  doi = {10.1016/j.enconman.2024.119084},
  pages = {119084},
  journaltitle = {Energy Conversion and Management},
  shortjournal = {Energy Conversion and Management},
  author = {Feng, Renhua and Yu, Jing and Zhao, Zhichao and Hua, Zhanye and He, Jian and Shu, Xing},
  urldate = {2026-03-13},
  date = {2024-12},
  langid = {english},
  journal = {Energy Conversion and Management},
  year = {2024},
  month = dec,
  language = {en}
}

@article{jiaHealthconsciousEnergyManagement2025,
  title = {Health-conscious energy management for fuel cell vehicles: {An} integrated thermal management strategy for cabin and energy source systems},
  volume = {333},
  issn = {03605442},
  url = {https://linkinghub.elsevier.com/retrieve/pii/S036054422502972X},
  doi = {10.1016/j.energy.2025.137330},
  shorttitle = {Health-conscious energy management for fuel cell vehicles},
  pages = {137330},
  journaltitle = {Energy},
  shortjournal = {Energy},
  author = {Jia, Chunchun and Liu, Wei and He, Hongwen and Chau, K.T.},
  urldate = {2026-02-25},
  date = {2025-10},
  langid = {english},
  journal = {Energy},
  year = {2025},
  month = oct,
  language = {en}
}

@article{juIntegratedOptimizationEnergy2025,
  title = {Integrated optimization of energy management and thermal control strategies for fuel-cell heavy truck},
  volume = {145},
  issn = {03603199},
  url = {https://linkinghub.elsevier.com/retrieve/pii/S036031992502703X},
  doi = {10.1016/j.ijhydene.2025.05.388},
  pages = {928--941},
  journaltitle = {International Journal of Hydrogen Energy},
  shortjournal = {International Journal of Hydrogen Energy},
  author = {Ju, Fei and Jiang, Yuheng and Zhuang, Weichao and Li, Bingbing and Dai, Jianguo},
  urldate = {2026-02-25},
  date = {2025-07},
  langid = {english},
  journal = {International Journal of Hydrogen Energy},
  year = {2025},
  month = jul,
  language = {en}
}

\end{document}